\documentclass[twoside,twocolumn,9pt]{article}
\usepackage{extsizes}
\usepackage[super,sort&compress,comma]{natbib}
\usepackage[version=3]{mhchem}
\usepackage[left=1.5cm, right=1.5cm, top=1.785cm, bottom=2.0cm]{geometry}
\usepackage{balance}
\usepackage{sectsty}
\usepackage{graphicx}
\usepackage{lastpage}
\usepackage[format=plain,justification=justified,singlelinecheck=false,font={stretch=1.125,small,sf},labelfont=bf,labelsep=space]{caption}
\usepackage{float}
\usepackage{fancyhdr}
\usepackage{fnpos}
\usepackage[english]{babel}
\addto{\captionsenglish}{%
  
}
\usepackage{array}
\usepackage{droidsans}
\usepackage{charter}
\usepackage[T1]{fontenc}
\makeatletter\input{t1cmss.fd}\makeatother
\DeclareFontShape{T1}{cmss}{b}{n}{<->ssub*cmss/bx/n}{}
\DeclareFontShape{T1}{cmss}{b}{it}{<->ssub*cmss/bx/it}{}
\DeclareFontShape{T1}{cmss}{b}{sl}{<->ssub*cmss/bx/sl}{}
\usepackage[usenames,dvipsnames]{xcolor}
\usepackage{setspace}
\usepackage[compact]{titlesec}
\usepackage{amsmath,amssymb,amsfonts}
\usepackage{booktabs}
\usepackage{hyperref}

\usepackage{epstopdf}

\definecolor{cream}{RGB}{222,217,201}

\begin{document}

\pagestyle{fancy}
\thispagestyle{plain}
\fancypagestyle{plain}{
\renewcommand{\headrulewidth}{0pt}
}

\makeFNbottom
\makeatletter
\renewcommand\LARGE{\@setfontsize\LARGE{15pt}{17}}
\renewcommand\Large{\@setfontsize\Large{12pt}{14}}
\renewcommand\large{\@setfontsize\large{10pt}{12}}
\renewcommand\footnotesize{\@setfontsize\footnotesize{7pt}{10}}
\makeatother

\renewcommand{\thefootnote}{\fnsymbol{footnote}}
\renewcommand\footnoterule{\vspace*{1pt}%
\color{cream}\hrule width 3.5in height 0.4pt \color{black}\vspace*{5pt}}
\setcounter{secnumdepth}{5}

\makeatletter
\renewcommand\@biblabel[1]{#1}
\renewcommand\@makefntext[1]%
{\noindent\makebox[0pt][r]{\@thefnmark\,}#1}
\makeatother
\renewcommand{\figurename}{\small{Fig.}~}
\sectionfont{\sffamily\Large}
\subsectionfont{\normalsize}
\subsubsectionfont{\bf}
\setstretch{1.125} 
\setlength{\skip\footins}{0.8cm}
\setlength{\footnotesep}{0.25cm}
\setlength{\jot}{10pt}
\titlespacing*{\section}{0pt}{4pt}{4pt}
\titlespacing*{\subsection}{0pt}{15pt}{1pt}

\fancyfoot{}
\fancyfoot[LO,RE]{\vspace{-7.1pt}\includegraphics[height=9pt]{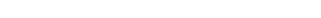}}
\fancyfoot[CO]{\vspace{-7.1pt}\hspace{13.2cm}\includegraphics{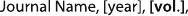}}
\fancyfoot[CE]{\vspace{-7.2pt}\hspace{-14.2cm}\includegraphics{head_foot/RF}}
\fancyfoot[RO]{\footnotesize{\sffamily{1--\pageref{LastPage} ~\textbar  \hspace{2pt}\thepage}}}
\fancyfoot[LE]{\footnotesize{\sffamily{\thepage~\textbar\hspace{3.45cm} 1--\pageref{LastPage}}}}
\fancyhead{}
\renewcommand{\headrulewidth}{0pt}
\renewcommand{\footrulewidth}{0pt}
\setlength{\arrayrulewidth}{1pt}
\setlength{\columnsep}{6.5mm}
\setlength\bibsep{1pt}

\makeatletter
\newlength{\figrulesep}
\setlength{\figrulesep}{0.5\textfloatsep}

\newcommand{\topfigrule}{\vspace*{-1pt}%
\noindent{\color{cream}\rule[-\figrulesep]{\columnwidth}{1.5pt}} }

\newcommand{\botfigrule}{\vspace*{-2pt}%
\noindent{\color{cream}\rule[\figrulesep]{\columnwidth}{1.5pt}} }

\newcommand{\dblfigrule}{\vspace*{-1pt}%
\noindent{\color{cream}\rule[-\figrulesep]{\textwidth}{1.5pt}} }

\makeatother

\twocolumn[
  \begin{@twocolumnfalse}
{\includegraphics[height=30pt]{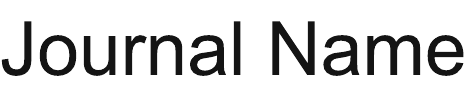}\hfill\raisebox{0pt}[0pt][0pt]{\includegraphics[height=55pt]{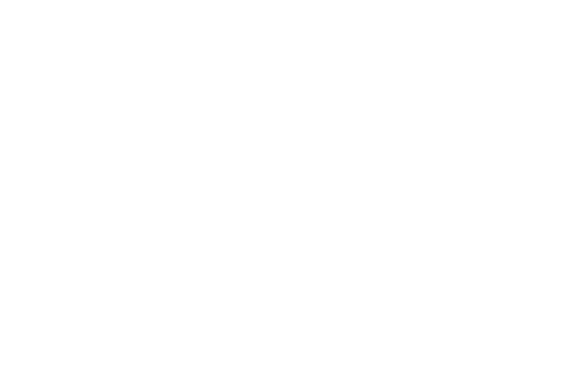}}\\[1ex]
\includegraphics[width=18.5cm]{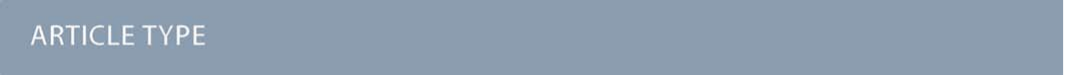}}\par
\vspace{1em}
\sffamily
\begin{tabular}{m{4.5cm} p{13.5cm} }

\includegraphics{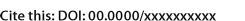} & \noindent\LARGE{\textbf{Molecule-to-film discovery of hosts for n-type charge-generation layers in tandem OLEDs$^\dag$}} \\
\vspace{0.3cm} & \vspace{0.3cm} \\

 & \noindent\large{Jaehoon Kim,\textit{$^{a\ddag}$} Jaesun Kim,\textit{$^{a\ddag}$} Jinmu You,\textit{$^{a}$} Jisu Kim$^{\ast}$\textit{$^{b}$} and Seungwu Han$^{\ast}$\textit{$^{abc}$}} \\

\includegraphics{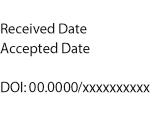} & \noindent\normalsize{Tandem organic light-emitting diodes (OLEDs) achieve higher luminance at a given current density by stacking emitting units in series and linking them via charge generation junctions. The n-type charge-generation layer (n-CGL) injects electrons into one unit, and the p-type charge-generation layer (p-CGL) injects holes into the other. Molecular screening can guide the search for n-CGL hosts, but electron transport and lithium doping are governed by how the molecules pack and how lithium coordinates within the amorphous solid film. Here we develop a molecule-to-film framework that integrates active exploration of molecular space guided by machine learning (ML) with atomistic film modeling. Starting from 1,10-phenanthroline, we construct a chemical space of 1.2 million molecules. Our active exploration strategy expands the chemical space to 1.7 million by combining uncertainty-guided active learning (AL) with an active augmentation (AA) algorithm that generates new promising candidate molecules. By simulating pristine films of 40 candidates, we show that electron mobility tracks hopping-path connectivity, not molecular reorganization energy, and identify several that surpass established hosts in both molecular score and mobility. Using SevenNet-Nano, a universal machine-learning interatomic potential (uMLIP), we then generate lithium-doped amorphous films of host candidates. We find that the variety of host--lithium complexes broadens the distribution of gap states and that lithium binds more strongly when nitrogen atoms from neighboring hosts participate in its coordination, which can help prevent lithium migration and improve OLED stability. Our framework provides a more realistic basis for n-CGL host discovery by accounting for the amorphous film environment of tandem OLEDs.} \\

\end{tabular}

 \end{@twocolumnfalse} \vspace{0.6cm}

  ]


\renewcommand*\rmdefault{bch}\normalfont\upshape
\rmfamily
\section*{}
\vspace{-1cm}


\footnotetext{\textit{$^{a}$~Department of Materials Science and Engineering, Seoul National University, Seoul 08826, Republic of Korea. E-mail: hansw@snu.ac.kr}}
\footnotetext{\textit{$^{b}$~Research Institute of Advanced Materials, Seoul National University, Seoul 08826, Republic of Korea. E-mail: kskjs1203@snu.ac.kr}}
\footnotetext{\textit{$^{c}$~Center for AI and Natural Sciences, Korea Institute for Advanced Study, Seoul 02455, Republic of Korea.}}

\footnotetext{\dag~Supplementary Information available}

\footnotetext{\ddag~These authors contributed equally to this work.}


\section{Introduction}

Tandem organic light-emitting diodes (OLEDs) have attracted interest for their high current efficiency, as several electroluminescent units connected in series can deliver higher luminance than a single unit at the same current density.\cite{kido2003,liao2004,kanno2006,chiba2016tandem,fung2016tandem} Between neighboring units, the n-type and p-type charge-generation layers (n-CGL and p-CGL) form a junction that supplies electrons to one unit and holes to the other. Under bias, an electron can transfer from the p-CGL host to the n-CGL host, leaving a hole in the p-CGL.\cite{kroger2007,kim2017} For a given ionization energy (IE) of the p-CGL host, a higher electron affinity (EA) of the n-CGL host favors electron transfer across the junction. If the n-CGL host EA is too high relative to that of the adjacent electron-transport layer (ETL), however, electron injection into the ETL becomes less favorable.\cite{park2022} The n-CGL is typically an organic layer doped with Li, and 1,10-phenanthroline (phenanthroline) derivatives such as bathocuproine (BCP) and bathophenanthroline (BPhen) are widely used as hosts.\cite{park2022,kim2017} As shown in Fig.~\ref{fig:framework}a, since Li can form a complex at the N,N pocket of phenanthroline, this host--Li coordination can promote electron transfer from the Li dopant to the host.\cite{kim2017,kim2025deterioration} To supply electrons efficiently to the emitting unit, an n-CGL host must therefore combine suitable energy levels and effective Li doping with electron transport through the film.\cite{kim2017,bin2020,kim2025deterioration}

One productive route to hosts that meet these requirements is human-guided molecular design, which has driven significant advances in OLED materials. In developing emitters\cite{uoyama2012,rajamalli2016} and charge-transport layers,\cite{nguyen2014,wang2015} researchers select functional groups for their expected contributions to target properties and evaluate the resulting molecules in devices. The same approach has produced high-performance n-CGL hosts containing phenanthroline.\cite{kim2017,bin2020,bin2019,li2025,muruganantham2026} However, such human-guided design typically explores only a limited set of molecular structures, leaving much of the accessible chemical space unexplored. To explore a wider chemical space, molecular design guided by machine learning (ML) has been applied to OLED materials as a more efficient alternative. In emitter screening, for example, molecular-level predictions provide a first estimate of key optical and electrical properties and have helped identify promising candidates.\cite{gomez2016,jeong2022}

ML-guided approaches to charge-transport materials have also been reported.\cite{atahan2019,kunkel2021,chen2022} These studies, however, used reorganization energy as a molecular descriptor for charge transport, which leaves out the intermolecular terms of the Marcus hopping rate.\cite{marcus1993,votca} The solid environment is therefore absent from the search, although mobility can vary with molecular packing even at the same reorganization energy.\cite{baessler1993,tan2023} Extending such searches to n-CGL hosts requires accounting for both packing-dependent transport and the electronic states introduced by Li doping. Previous calculations on Li bound to phenanthroline have examined dopant interactions and electronic states of the resulting complex to explain the effect of the dopant.\cite{kim2025deterioration,muruganantham2026} A single complex cannot explain the broad distribution of gap states observed by photoemission in Li-doped films,\cite{parthasarathy2001,kim2017} making the solid-state environment important for understanding the gap-state distribution as well as electron transport.

For charge transport, the all-atom optimized potentials for liquid simulations (OPLS-AA) force field,\cite{oplsaa1996} widely used for organic materials, can model the packing of the pristine film. In a Li-doped film, however, its fixed partial charges and predefined bonds cannot capture the changes in charge distribution and bonding that accompany Li coordination.\cite{riniker2018} Universal machine-learning interatomic potentials (uMLIPs) offer an alternative for modeling changes in Li coordination without a predefined bonding topology. Such potentials can describe diverse materials, from molecular systems to metals, within a single model\cite{batatia2023,park2024sevennet,kim2026omni} and have been applied successfully to organic electrolytes.\cite{ju2025,sevennetnano2026}

Here, we develop a molecule-to-film framework for n-CGL host discovery that couples active exploration of molecular space with atomistic modeling of pristine and Li-doped films. Starting from 1.2 million phenanthroline derivatives, we use predicted molecular scores and their uncertainties to guide active learning (AL), while our active augmentation (AA) algorithm generates new candidates from promising parents across the EA windows relevant to different p-CGL and ETL materials. AL and AA together expand the pool to 1.7 million molecules, and all the hosts selected for film modeling originate from AA. Because molecular scores alone cannot establish whether electron hops connect across a film, we compare the electron mobilities of the 40 candidates in their pristine films. For the ten hosts selected as the two most mobile in each EA window, simulations with SevenNet-Nano, a lightweight uMLIP, provide the Li coordination environments needed to interpret the electronic states introduced by doping. Together, the film simulations distinguish hosts with similar molecular scores and show how packing affects electron transport and local coordination affects Li binding.

\section{Results}

\subsection{Molecule-to-film discovery framework}

\begin{figure}[t!]
    \centering
    \includegraphics{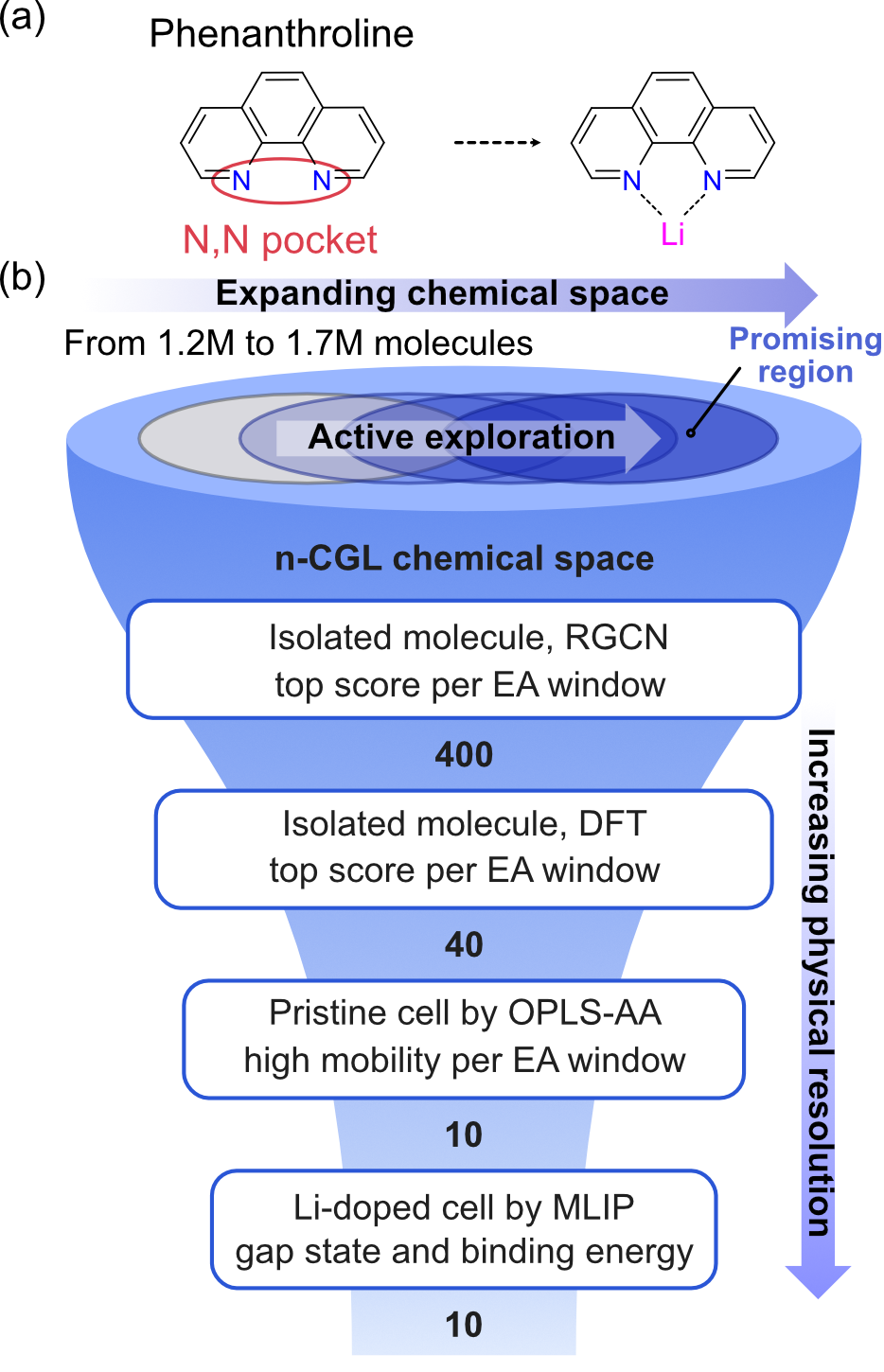}
    \caption{(a) Phenanthroline, the substructure shared by all host candidates. Its N,N pocket provides a coordination site for Li. (b) Molecule-to-film discovery framework. The top plane represents the phenanthroline-based chemical space, with overlapping blue regions marking successive rounds of exploration toward the promising region. RGCN predictions and a synthetic-accessibility filter narrow the pool of 1.7 million molecules. After DFT evaluation of 400 molecules, 40 are selected for pristine-film simulations with OPLS-AA. The two candidates with the highest out-of-plane electron mobility in each EA window, ten in all, are the final candidates. These ten hosts are also simulated as Li-doped films with the SevenNet-Nano uMLIP. Electronic states are calculated for complexes extracted from those films, and Li binding energies are evaluated in the annealed cells. Physical resolution increases from top to bottom.}
    \label{fig:framework}
\end{figure}

The molecule-to-film discovery framework, as shown in Fig.~\ref{fig:framework}b, starts with expansion of the chemical space by active exploration at the molecular level and progressively increases the physical resolution up to the solid state. At the molecular level, we use a relational graph convolutional network (RGCN),\cite{rgcn} a machine learning (ML) model that predicts molecular properties from molecular graphs. The model learns from density functional theory (DFT) calculations on selected molecules, allowing us to evaluate candidates throughout a vast chemical space. RGCN predictions guide active exploration in two ways. Active learning (AL) uses the predicted score and its uncertainty to select additional molecules for DFT calculations, while active augmentation (AA) expands the pool by generating new molecules from promising parents. The subsequent pristine and Li-doped amorphous-film stages address physical questions that cannot be resolved from isolated molecules. Each increase in physical resolution introduces information missing from the preceding representation, so that candidate discovery can proceed efficiently in molecular space while computationally intensive solid-state calculations are restricted to promising candidates.

We use molecular descriptors to screen the full pool for favorable electronic properties, then evaluate electron transport and Li coordination in films of the selected hosts. At molecular resolution, the descriptors must be inexpensive enough to evaluate for millions of candidates and must reflect the molecular factors that are relevant to device-level properties. We use the ionization energy (IE) and electron affinity (EA) of the host to define two screening criteria. The $\mathrm{IE}-\mathrm{EA}>3.2$~eV cutoff screens for optical transparency, and the EA windows account for the alignment needed for the n-type charge-generation layer (n-CGL) host to accept electrons from the p-type charge-generation layer (p-CGL) and inject them into the adjacent electron-transport layer (ETL). The remaining descriptors, $\lambda$ and the single-complex $\Delta_{\mathrm{Li}}$, characterize molecular contributions to charge transport and Li-induced charge generation, respectively. To evaluate transport in the solid, we generate pristine amorphous films by simulating deposition with the all-atom optimized potentials for liquid simulations (OPLS-AA) force field and calculate the electron mobility of the resulting morphologies with the Versatile Object-Oriented Toolkit for Coarse-Graining Applications (VOTCA) workflow.\cite{votca} When Li is added, however, the fixed charges and predefined bonds in OPLS-AA limit its ability to describe how Li binds to different hosts. We therefore use SevenNet-Nano, a universal machine-learning interatomic potential (uMLIP), for melt--quench annealing (MQA) of the Li-doped films and extract the host--Li complexes that form. The Li-induced gap states are then evaluated by DFT calculations on the graph-extracted complexes, and the Li binding energies are obtained with SevenNet-Nano. Charge transport and Li-induced charge generation, represented at the molecular stage by $\lambda$ and the single-complex $\Delta_{\mathrm{Li}}$, are re-evaluated with solid-state resolution as the mobility of the amorphous film and the coordination complexes of the doped solid.

The final selection is made on the basis of pristine-film mobility, and the Li-doped films are then analyzed for the selected candidates. A promising host should support fast electron transport before doping and form shallow rather than deeply trapping Li-induced states after doping. We therefore select ten hosts by their pristine-film mobility and model their Li-doped films to determine how each host coordinates Li and where the resulting states fall within the gap. Modeling the pristine and Li-doped films allows us to assess whether promising molecular candidates remain favorable in the real amorphous solid environment.

\subsection{Initial n-CGL chemical space expansion}
\label{sec:initial}
\begin{figure*}[t!]
    \centering
    \includegraphics{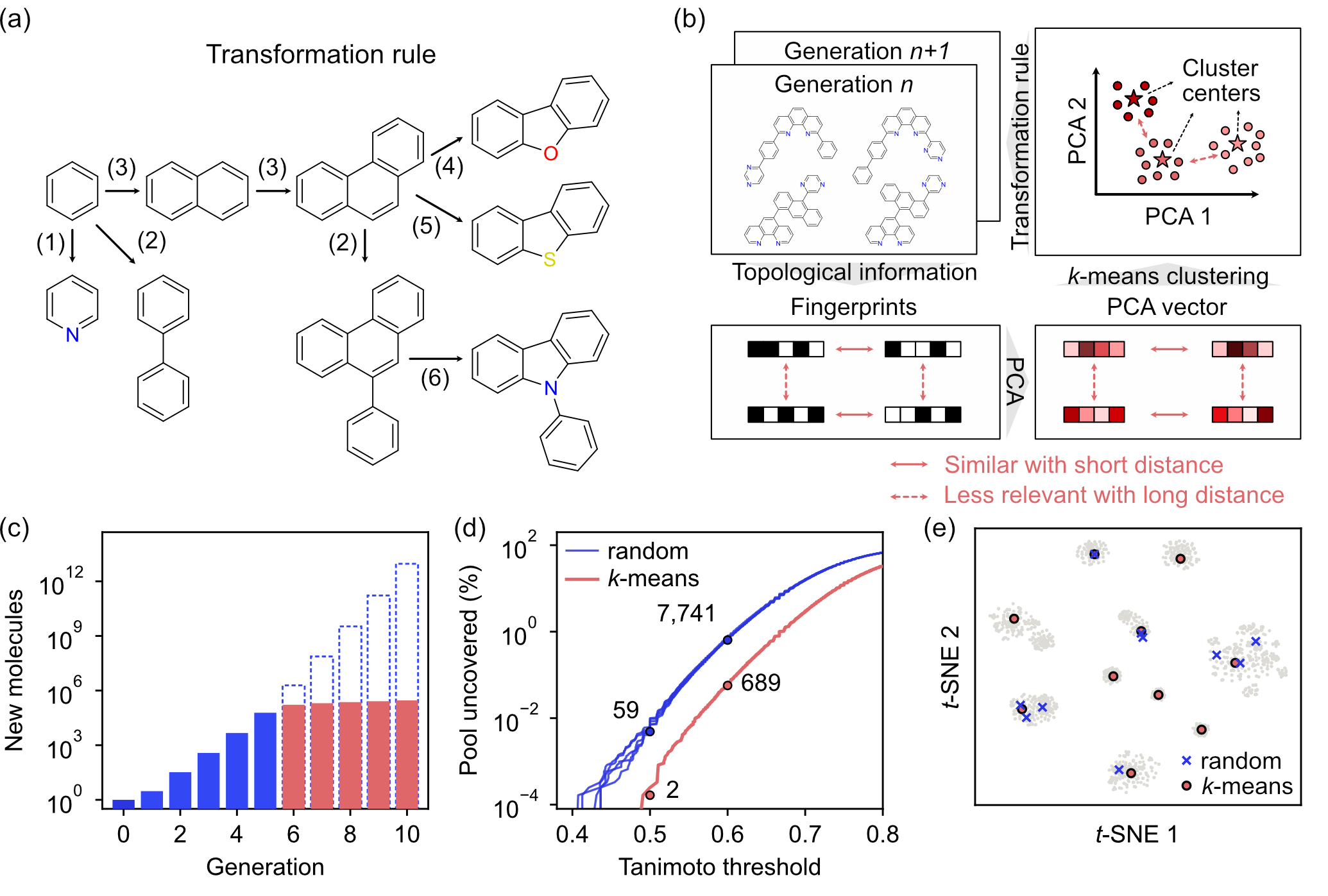}
    \caption{Construction and representative sampling of the initial phenanthroline-based chemical space. (a) Rules 1 to 3 illustrate carbon-to-nitrogen substitution, aryl coupling, and six-membered-ring fusion on benzene-derived examples. Rules 4 to 6 illustrate bridging by oxygen, sulfur, and nitrogen, respectively. (b) Representative propagation. Molecules of generation $n$ are encoded as Morgan fingerprints, projected onto principal components, and clustered by $k$-means. The molecule nearest each cluster center becomes a parent to which the transformation rules are applied for generation $n+1$. Solid red arrows mark nearby pairs, and dashed red arrows mark distant pairs in each representation. (c) Number of newly generated molecules per generation. Filled bars show the actual counts, in blue for the seed and generations 1 to 5 and in red for generations 6 to 10. Open dashed bars show the extrapolated counts under continued exhaustive propagation. The projected space exceeds $10^{13}$ molecules by generation 10, whereas representative propagation keeps each generation at $2$ to $3\times10^{5}$ molecules. (d) Coverage of the initial pool by the 5,000 cluster-selected molecules. Curves show the percentage of unselected molecules whose nearest selected molecule has a Tanimoto similarity below the threshold, for $k$-means selection (red) and five random selection trials (blue). The labels give the corresponding numbers of molecules at thresholds of 0.5 and 0.6. Random selection leaves $59\pm9$ molecules below 0.5 and $7{,}741\pm377$ below 0.6, whereas clustering leaves 2 and 689. (e) A $t$-SNE map of 3,564 molecules (gray) belonging to ten clusters drawn at random from the original 5,000 clusters. Red circles are the ten molecules that were selected from these clusters in the original $k=5{,}000$ clustering. When the 3,564 molecules are re-clustered with $k=10$, each of the ten new clusters contains exactly one of them. Ten molecules drawn at random from the same 3,564 (blue crosses) cover five clusters.}
\label{fig:initial} 
\end{figure*}

We construct an initial pool of 1.2 million derivatives of 1,10-phenanthroline (phenanthroline) as the starting point for active exploration. AA later expands the initial pool, as described in Section~\ref{sec:active_exploration}. We begin with phenanthroline (Fig.~\ref{fig:framework}a), a common motif in n-CGL hosts, because its two N atoms provide a binding site for Li. We expand the chemical space from phenanthroline by repeatedly applying predefined molecular transformation rules (Fig.~\ref{fig:initial}a and Table~S1). Each round of expansion produces a new generation of molecules that form a pool from which parents are selected for the next round. The six rules are designed to introduce structural motifs frequently observed in electron-transport and n-CGL materials, including aromatic rings, nitrogen-containing heteroaromatic rings, and carbazole, dibenzofuran, and dibenzothiophene units,\cite{kim2017,yamada2011,kang2016} while maintaining at least one intact phenanthroline Li-binding site. In contrast, functional groups and substructures less directly related to n-CGL host design, such as long alkyl chains, fluorinated substituents, and triphenylamine-like hole-transport motifs, are not included in the rules, which avoids unnecessarily expanding the search space.

To limit the growth of the initial pool over ten generations, we use exhaustive propagation for the first five generations and representative propagation for the next five, as shown in Fig.~\ref{fig:initial}b,c. During exhaustive propagation, the transformation rules are applied to every molecule of the preceding generation. Starting from a single phenanthroline molecule at generation 0, exhaustive propagation produces 3, 33, 376, 4,686, and 60,615 new molecules in generations 1 to 5, respectively, shown as blue bars in Fig.~\ref{fig:initial}c. However, continued exhaustive propagation would produce on the order of $10^{13}$ molecules by generation 10. Therefore, for generations 6 to 10, we limit pool growth by representative propagation (Fig.~\ref{fig:initial}b), selecting 5,217 representative parent molecules from the preceding generation. To select the parents, we reduce the dimensionality of the Morgan fingerprint\cite{rogers2010} of each molecule using principal component analysis (PCA), cluster the molecules by $k$-means, and select the molecule closest to each cluster center as a parent for the next generation. Applying transformation rules to the selected parents produces on the order of $10^{5}$ new molecules for each generation, shown as red bars in Fig.~\ref{fig:initial}c. Representative propagation therefore limits the rapid growth expected from exhaustive enumeration while still generating approximately 1.2 million unique phenanthroline derivatives.

The molecules sampled by clustering represent the structural diversity of the initial pool better than a randomly sampled set. To assess structural coverage, we compare the cluster-based selection with five sets of 5,000 molecules drawn at random with different seeds, as shown in Fig.~\ref{fig:initial}d. For each molecule in the remaining pool, we calculate the Tanimoto similarity between its Morgan fingerprint and that of each of the 5,000 selected molecules. The largest of these 5,000 values gives the Tanimoto similarity to the nearest molecule in the selected set. At every Tanimoto threshold, clustering leaves fewer uncovered molecules than random selection, by about an order of magnitude at thresholds up to 0.6. In a separate reduced-scale test illustrated in Fig.~\ref{fig:initial}e, we sample 3,564 molecules from the initial pool and repeat the clustering with $k=10$. The $t$-distributed stochastic neighbor embedding ($t$-SNE) map\cite{vandermaaten2008} shows that clustering distributes the selected molecules across different regions of the sampled molecular space, while random selection leaves some regions unrepresented. We repeat the random selection of ten molecules 200 times, and none of the selections covers all ten clusters (Fig.~S1). These nearest-neighbor similarity and cluster-coverage tests demonstrate that clustering selects molecules that represent the molecules in the pool and cover its different regions, which supports using clustering to select the initial DFT training set for predicting molecular properties across the pool.

\subsection{Active exploration of the n-CGL chemical space}
\label{sec:active_exploration}

\begin{figure*}[t!]
    \centering
    \includegraphics{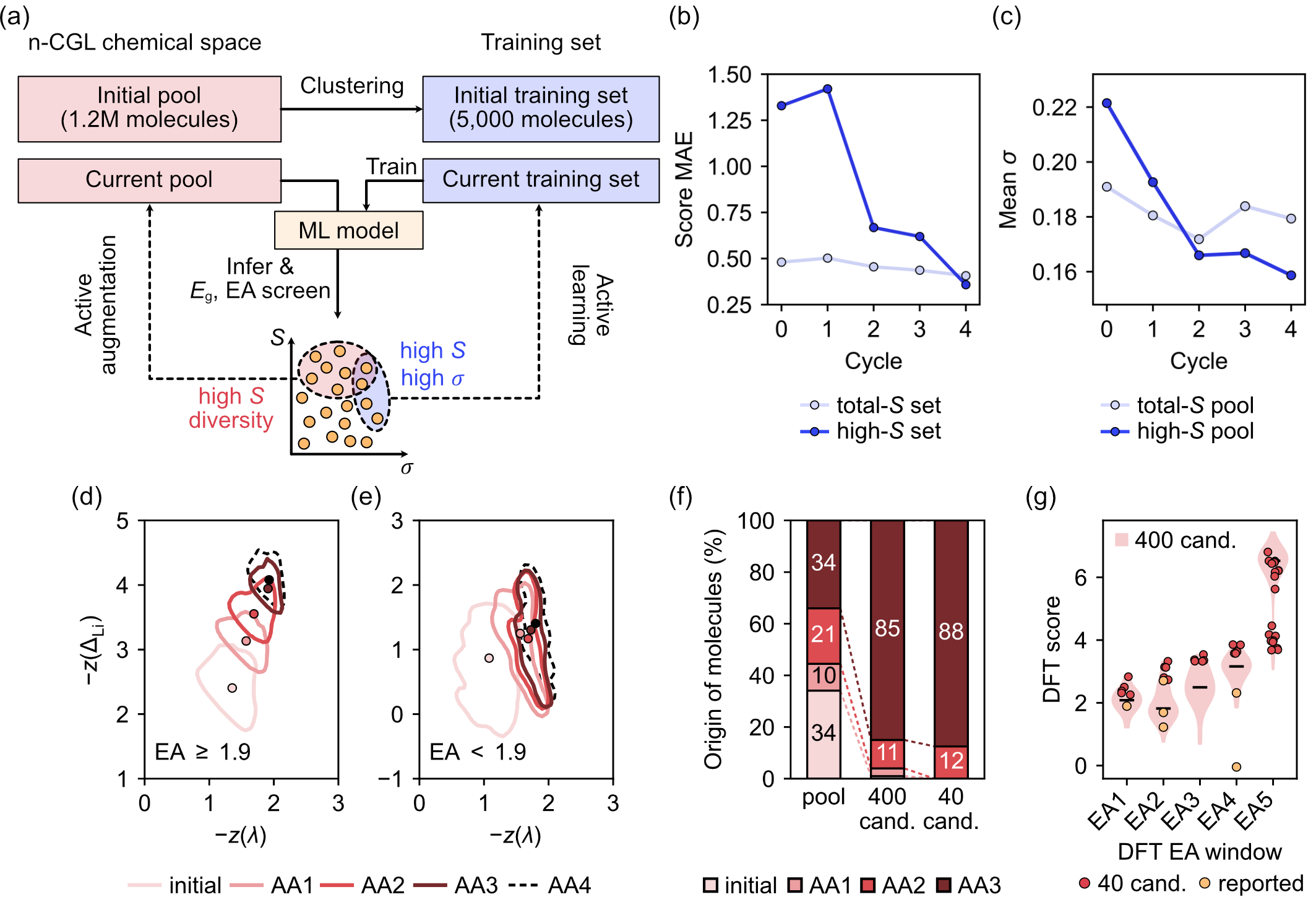}
    \caption{Active exploration of the n-CGL chemical space. (a) Schematic workflow of active exploration. To train and evaluate the RGCN, we use the clustering procedure in Section~\ref{sec:initial} to select 5,000 molecules from the initial pool for DFT labeling. The RGCN trained on the current training set predicts the molecular properties and the uncertainty in the predicted score $\sigma$ for the current pool, which is screened by $E_{\mathrm{g}}=\mathrm{IE}-\mathrm{EA}$ and EA. For AL, molecules are ranked within each EA window by the upper confidence bound on the predicted score, $\mathcal{S}+\alpha\sigma$, and the selected molecules are labeled by DFT and added to the training set. For AA, structurally diverse parents are chosen from the high-score region to generate new molecules for the pool. (b) Score MAE by cycle on a test set of 580 molecules (light blue) and on the 33 of them in the high-score region (blue). Cycle 0 shows the initial model, and cycles 1 to 4 show the model after each AL update. (c) Mean $\sigma$ of $\mathcal{S}$ by cycle over the final pool (light blue) and over its high-$\mathcal{S}$ pool (blue). (d, e) 90\% density contours of the top 10\% of molecules by $\mathcal{S}$ in the $-z(\lambda)$ and $-z(\Delta_{\mathrm{Li}})$ plane for the initial and AA-generated pools, evaluated with the final RGCN, (d) in the EA $\geq 1.9$~eV window and (e) the pooled EA $< 1.9$~eV windows. The dashed contour denotes AA4, an additional round used to test saturation. Dots mark the centroids. (f) Origin of the molecules by AA cycle in the screened pool, the 400 DFT-validated candidates, and the final 40 candidates. (g) DFT-computed $\mathcal{S}$ of the 400 validated candidates by DFT-computed EA window. Shading shows the distribution, horizontal lines the median, red circles the 40 candidates selected for film modeling, and yellow circles the reported hosts evaluated with the same protocol.}
    \label{fig:exploration}
\end{figure*}

Starting from the initial chemical space, we developed an active exploration strategy to discover promising n-CGL host molecules by iteratively refining the RGCN model and generating new molecules from promising parents, as shown in Fig.~\ref{fig:exploration}a. To train the RGCN, we select 5,000 molecules from the initial pool for DFT calculations by the same clustering used in representative propagation. The RGCN trained on molecular DFT data predicts IE, EA, $\lambda$, and $\Delta_{\mathrm{Li}}$ and uses Monte Carlo dropout\cite{mcdropout} to estimate the uncertainty $\sigma$ of the molecular score. Active exploration combines AL and AA, which are guided by the predicted molecular properties and predictive uncertainty of the RGCN. AL retrains the RGCN on additional molecules selected by their predicted score and its uncertainty, whereas AA expands the chemical space by applying the transformation rules to high-scoring parents chosen to preserve structural diversity (Section~\ref{sec:methods_al_aa}). AA preserves diversity among parents because ranking the parent molecules purely by score would select similar molecules. Together, AL and AA make active exploration more effective at refining the RGCN and at sampling diverse, promising molecules.

Molecules in the pool are ranked as promising hosts by a score that favors a small electron reorganization energy and a shallow Li-induced state,
\begin{equation}
\mathcal{S}=-z(\lambda)-z(\Delta_{\mathrm{Li}}),
\label{eq:score}
\end{equation}
where $z$ standardizes each quantity against its distribution in the initial 4,000-molecule training set (Fig.~S2). Here, $\lambda$ is the host reorganization energy and $\Delta_{\mathrm{Li}}$ is the IE of a one-host--one-Li complex with Li at the phenanthroline N,N pocket minus the EA of the isolated host. Before AL and AA, we screen the molecules by $\mathrm{IE}-\mathrm{EA}>3.2$~eV as a transparency criterion. To account for the energy-level alignment required by different adjacent layers, such as the p-CGL, we consider five EA windows, denoted EA1 to EA5, spanning $[1.5,1.6)$, $[1.6,1.7)$, $[1.7,1.8)$, $[1.8,1.9)$, and $[1.9,\infty)$ eV. In both AL and AA, molecules are sampled independently within each EA window, with a sampling ratio of 1:1:1:1:4 across EA1 to EA5. We perform four AL cycles and three AA cycles, denoted AL1 to AL4 and AA1 to AA3, which give the final RGCN trained on 6,600 DFT-labeled molecules and the final pool of 1.7 million molecules.

AL improves the accuracy and confidence of the RGCN in the high-$\mathcal{S}$ region. Figure~\ref{fig:exploration}b shows that the mean absolute error (MAE) of the predicted score on the test set (light blue) decreases only slightly over the four AL cycles, while the score MAE on the high-$\mathcal{S}$ subset (blue) falls from 1.33 to 0.36. The mean uncertainty of $\mathcal{S}$ shows a similar trend in Fig.~\ref{fig:exploration}c, falling by 6\% across the total pool (light blue), but by 28\% in the high-$\mathcal{S}$ pool (blue). In both panels the high-$\mathcal{S}$ blue curve starts above the full-set light blue curve and crosses below it as the AL cycles proceed, showing that the improvement is concentrated in the high-$\mathcal{S}$ region as intended. On the full test set of 660 molecules, the final model achieves MAEs of 0.05, 0.05, 0.03, and 0.05~eV for IE, EA, $\lambda$, and $\Delta_{\mathrm{Li}}$ (Fig.~S3), indicating that AL4-RGCN is accurate enough for molecular property screening. With its accuracy and confidence established in the high-$\mathcal{S}$ region, the final RGCN is used for all following analyses, the evaluation of the AA cycles and the selection of candidates.

AA expands the chemical space toward higher molecular scores. To track changes in the high-score region, we compare the initial pool and the AA-generated pools under the same filters for candidate selection. Figure~\ref{fig:exploration}d shows that in EA5 the high-score region shifts toward more favorable descriptor values over successive AA cycles. In AA4, an additional round used to test saturation, the high-score region overlaps that of AA3 and extends only slightly beyond it. Figure~\ref{fig:exploration}e shows the same trend for the molecules of EA1 to EA4 taken together. We therefore combine the initial pool with the molecules generated through the third AA cycle to form the final pool of 1.7 million molecules.

To select 40 candidates for solid-state calculations, we first use the final RGCN to narrow the pool to 400 molecules for DFT evaluation. The pool is screened using the transparency criterion, the structural rules used in AA, and a synthetic-accessibility score\cite{ertl2009} of at most 3.2. Within each predicted EA window, molecules are taken in descending score order and, to preserve diversity, any molecule whose Tanimoto similarity to an already selected molecule is 0.7 or higher is not selected (Fig.~S4). We select 50 molecules from each of EA1 to EA4 and 200 from EA5, for a total of 400. All subsequent analyses use the DFT-computed properties of these 400 molecules, with their EA windows reassigned from the DFT values (Fig.~S5). After excluding molecules with more than two nitrogen atoms in any fused-ring system, we select the five highest-scoring molecules in each of EA1 to EA4 and the 20 highest in EA5, for a total of 40 candidates. Figure~\ref{fig:exploration}f shows that the majority of the selected candidates originate from AA, and that 5 of the 40 candidates come from AA2 and 35 from AA3. By generating new molecules from high-scoring parents, AA enabled us to identify promising hosts that even an exhaustive search of the initial pool would have missed. The 40 candidates are labeled by their EA window, their rank within that window, and the AA cycle in which they were generated, as in EA1-1-AA3 (Fig.~S6, Table~S4).

To benchmark the candidate scores against established hosts, we compute the same DFT properties for the reported materials listed in Table~S3. Figure~\ref{fig:exploration}g shows that the 400 candidates include molecules whose scores exceed those of the reported hosts (yellow dots) in comparable EA windows. Three EA windows contain at least one reported host with a molecular score. The highest-scoring reference in each is 9,10-bis[3-(1,10-phenanthrolin-2-yl)phenyl]phenanthrene (PA-mPDPhen)~\cite{muruganantham2026} in EA1, 1,3-bis(9-phenyl-1,10-phenanthrolin-2-yl)benzene (BPPB)~\cite{kim2025deterioration} in EA2, and 2,9-bis(naphthalen-2-yl)-4,7-diphenyl-1,10-phenanthroline (NBPhen)~\cite{chu2014nbphen} in EA4. Their scores of 1.90, 2.71, and 2.32, respectively, fall within the range of our 400 high-scoring candidates, indicating that the molecular score assigns high ranks to established hosts and supporting its use as a screening criterion. In EA1, EA2, and EA4, all five selected candidates in each window score above the highest-scoring reported host in that window. Whether the selected hosts also support efficient electron transport depends on how they pack in the film, which we examine next for all 40 candidate molecules.

\subsection{Pristine-film morphology and charge transport}
\label{sec:pristine}

\begin{figure*}[t!]
    \centering
    \includegraphics{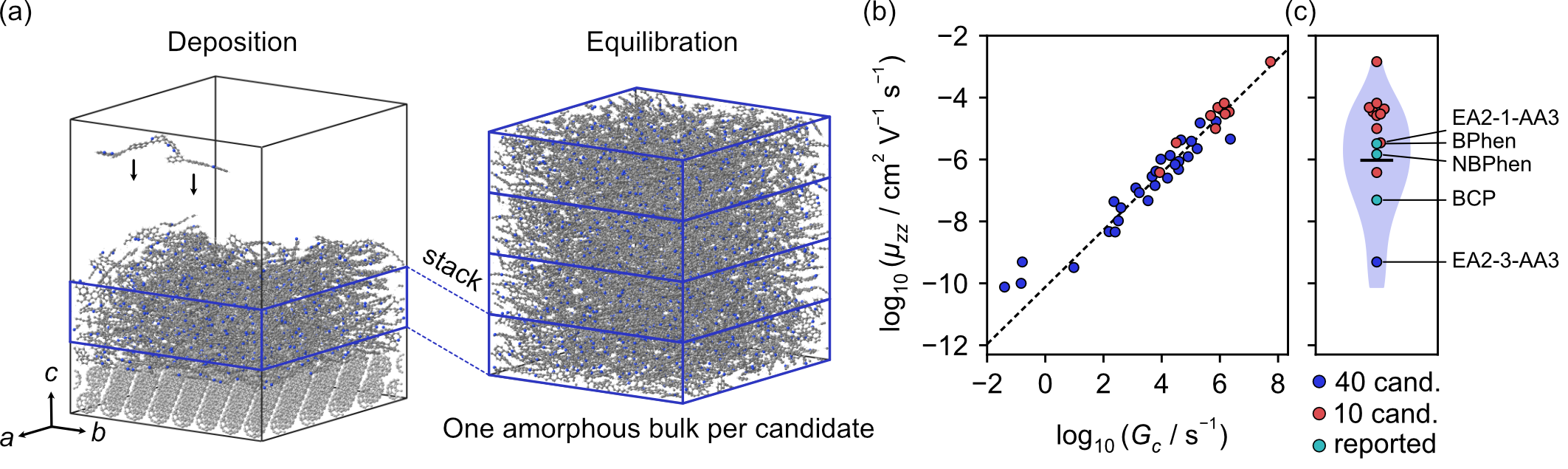}
    \caption{Pristine-film morphology and electron transport of the 40 candidates. (a) Each candidate is deposited on a C$_{60}$ substrate, and a slab of about 20~\AA{} is cut from the bulk-like region along the film normal ($c$ axis). The slab is stacked four times along the same axis and equilibrated to give one amorphous bulk cell for the transport calculations. (b) Out-of-plane electron mobility $\mu_{zz}$ versus the critical conductance $G_c$. The dashed line is a linear fit. (c) Distribution of $\mu_{zz}$ over the 40 candidates (blue shading), with the mobilities of BPhen, BCP, and NBPhen (green) calculated using the same workflow except that their torsions are not refitted. The horizontal line marks the median. Red points indicate the ten selected candidates in panels b and c, and blue points indicate the remaining candidates. For three candidates, the carrier remained trapped during the simulation, so only upper bounds on mobility are reported (Supplementary Note~4).}
    \label{fig:pristine}
\end{figure*}

\begin{table*}[t]
\caption{\ The ten final candidates and the reference hosts. IE$-$EA, EA, and $\lambda$ refer to the isolated host, whereas $\Delta_{\mathrm{Li}}$ also uses the IE of the host--Li complex. The last two columns give the molecular score $\mathcal{S}$ and $\log_{10}\mu_{zz}$, with the out-of-plane mobility calculated by kinetic Monte Carlo and expressed in cm$^2$~V$^{-1}$~s$^{-1}$}
\label{tab:final_candidates}
\centering
\small
\begin{tabular}{lrrrrrr}
\toprule
Material & IE$-$EA & EA & $\lambda$ & $\Delta_{\mathrm{Li}}$ & $\mathcal{S}$ & $\log_{10}\mu_{zz}$ \\
 & (eV) & (eV) & (eV) & (eV) & & ($\mu_{zz}$ in cm$^2$~V$^{-1}$~s$^{-1}$) \\
\midrule
EA1-2-AA3  & 3.76 & 1.57 & 0.14 & 1.15 & 2.50 & $-$5.00 \\
EA1-3-AA3  & 3.63 & 1.56 & 0.15 & 1.17 & 2.38 & $-$4.37 \\
EA2-1-AA3  & 3.54 & 1.69 & 0.12 & 1.05 & 3.32 & $-$5.46 \\
EA2-5-AA2  & 3.51 & 1.66 & 0.12 & 1.17 & 2.74 & $-$6.42 \\
EA3-1-AA3  & 3.46 & 1.74 & 0.13 & 0.99 & 3.54 & $-$4.46 \\
EA3-3-AA3  & 4.02 & 1.74 & 0.13 & 1.02 & 3.35 & $-$4.58 \\
EA4-1-AA3  & 3.27 & 1.85 & 0.17 & 0.82 & 3.86 & $-$2.84 \\
EA4-5-AA3  & 3.26 & 1.86 & 0.19 & 0.84 & 3.58 & $-$4.32 \\
EA5-13-AA3 & 3.26 & 1.90 & 0.17 & 0.78 & 4.17 & $-$4.53 \\
EA5-14-AA3 & 3.53 & 1.98 & 0.19 & 0.74 & 4.13 & $-$4.18 \\
\midrule
BPhen  & 4.80 & 1.33 & 0.40 & 1.53 & $-$2.78 & $-$5.49 \\
BCP    & 4.80 & 1.17 & 0.30 & 1.64 & $-$2.15 & $-$7.31 \\
NBPhen & 3.72 & 1.80 & 0.22 & 1.00 & $+$2.32 & $-$5.83 \\
\bottomrule
\end{tabular}
\end{table*}

In the pristine amorphous films, out-of-plane electron mobility depends on the connectivity of the hopping network and cannot be predicted from molecular descriptors alone. For each of the 40 candidates from the molecular stage, we deposit an amorphous film with the DFT-tuned OPLS-AA force field, cut a bulk window from it, stack the window four times, and equilibrate the stacked cell as shown in Fig.~\ref{fig:pristine}a. We then calculate the out-of-plane mobility $\mu_{zz}$ from equilibrated solid structures with VOTCA.\cite{votca} Electron transport in the film is described as hopping between neighboring molecules at the Marcus rate
\begin{equation}
k_{ij}=\frac{2\pi}{\hbar}\frac{|J_{ij}|^2}{\sqrt{4\pi\lambda k_{\mathrm{B}}T}}\exp\left[-\frac{(\Delta E_{ij}+\lambda)^2}{4\lambda k_{\mathrm{B}}T}\right],
\label{eq:marcus}
\end{equation}
where $\lambda$ is the intramolecular reorganization energy, $J_{ij}$ is the electronic coupling between molecules $i$ and $j$, and $\Delta E_{ij}$ is the difference between their site energies. The coupling $J_{ij}$ and the site-energy difference $\Delta E_{ij}$ are intermolecular properties that depend on the film structure. For each film, we summarize the variation in the site energies by their standard deviation $\sigma_e$ and the coupling by $\langle J^{2}r^{2}\rangle$, the mean of $J_{ij}^{2}r_{ij}^{2}$ over molecular pairs in contact, where $r_{ij}$ is the center-of-mass distance. $\mu_{zz}$ is obtained by kinetic Monte Carlo on the full hopping network with the rates $k_{ij}$ assigned to each hopping pair (Section~\ref{sec:methods_pristine}).

We model the amorphous solids by simulated deposition rather than MQA, because deposition reproduces the morphology-dependent properties of real films. The two protocols are compared for bathophenanthroline (BPhen), bathocuproine (BCP), and NBPhen, giving nearly the same densities for all three hosts (Table~S5). For BPhen and BCP, both protocols also give densities close to the experimental thin-film values.\cite{xiang2007} Molecular orientation, however, does distinguish the two protocols. MQA cells are isotropic for all three hosts, whereas deposited films are isotropic for BPhen and BCP and anisotropic for NBPhen, with a long-axis order parameter $S_{\mathrm{long}}=-0.16$, in agreement with the reported optical anisotropy of NBPhen.\cite{salehi2018} Because molecular orientation affects intermolecular packing and, hence, the transfer integrals relevant to charge transport,\cite{tan2023} the deposition protocol is used for all 40 candidates.

With the deposition protocol established, we use the film properties in Table~S6 to examine how molecular orientation relates to intermolecular coupling across the 40 candidates. All 40 films have negative $S_{\mathrm{long}}$, which means that the molecular long axes lie preferentially in the film plane, but the degree of molecular orientation ranges from strongly oriented films to nearly isotropic ones. As the molecular aspect ratio $L/T$ increases, $S_{\mathrm{long}}$ becomes more negative, indicating stronger in-plane alignment (Fig.~S7), as reported for linear-shaped electron-transport molecules in amorphous organic light-emitting diode (OLED) films.\cite{watanabe2019horizontal} Figure~S8 shows that $\langle J^{2}r^{2}\rangle$ increases with stronger in-plane alignment, indicating that molecular orientation influences electronic coupling in the film.

The out-of-plane mobility $\mu_{zz}$ of the pristine films, however, is not set by any single molecular or film descriptor. Figure~S9a shows that $\mu_{zz}$ calculated by kinetic Monte Carlo spans seven orders of magnitude with no correlation with $\lambda$, so the molecular reorganization energy alone cannot predict electron transport. The lack of correlation between $\lambda$ and $\mu_{zz}$ motivates examining film structure alongside molecular properties when screening for electron transport. The film descriptors $\sigma_e$ and $\langle J^{2}r^{2}\rangle$ also cannot fully explain the magnitude of the mobility (Fig.~S9b,c). For example, EA2-1-AA3 and EA2-3-AA3 have nearly the same $\lambda$ (0.12 and 0.11~eV), $\sigma_e$ (189 and 195~meV), and $\langle J^{2}r^{2}\rangle$ ($9.17$ and $7.76\times10^{-3}$~eV$^2$~\AA$^2$), but their $\mu_{zz}$ differ by about four orders of magnitude. Because $\lambda$ is intramolecular and $\sigma_e$ and $\langle J^{2}r^{2}\rangle$ are film averages, the descriptors miss the mobility difference between the two hosts. 

None of these descriptors shows whether the fast hops connect into a continuous path across the film. To relate these film-spanning paths to mobility, we define the critical conductance $G_c$. First, each hopping pair is assigned a conductance proportional to its rate from eqn~(\ref{eq:marcus}) weighted by the equilibrium occupation,\cite{miller1960,ambegaokar1971}
\begin{equation}
G_{ij}\propto k_{ij}p_i^{0},\qquad p_i^{0}=\frac{\exp(-E_i/k_{\mathrm{B}}T)}{\sum_j \exp(-E_j/k_{\mathrm{B}}T)},
\label{eq:conductance}
\end{equation}
where $E_i$ is the site energy of molecule $i$, and $G_{ij}$ is symmetric in $i$ and $j$ by detailed balance. Edges are then added to the network in descending order of $G_{ij}$ until a connected cluster first spans the cell along the film normal, and $G_c$ is the conductance of the last edge added. $G_c$ is the conductance of the weakest link on the first path to span the film. Figure~\ref{fig:pristine}b shows that $\log_{10}G_c$ closely tracks $\log_{10}\mu_{zz}$ across the candidate films ($R^2=0.94$). The correlation with critical conductance indicates that out-of-plane transport depends on how well the hopping paths connect across the film. The critical conductances of EA2-1-AA3 and EA2-3-AA3 differ by five orders of magnitude, consistent with the mobility difference of at least 3.85 orders of magnitude. The relationship between critical conductance and mobility is consistent with critical-path descriptions of hopping transport.\cite{ambegaokar1971}

We select the two candidates with the highest $\mu_{zz}$ in each EA window for Li-doped-film modeling, preserving the EA-window coverage of molecular screening. Figure~\ref{fig:pristine}c shows that the reference hosts (green circles) fall inside the distribution of the 40 candidates and that nine of the ten candidates (red circles) have mobilities similar to or higher than those of BPhen ($\log_{10}\mu_{zz}=-5.49$), NBPhen ($-5.83$), and BCP ($-7.31$). The molecular and film properties of these ten candidates are summarized in Table~\ref{tab:final_candidates} together with those of the reference hosts. The doped-film stage then examines their Li-induced states, host--Li coordination, and Li binding energies, which pristine films cannot show.

\subsection{Role of host--Li coordination in gap states and Li binding}
\label{sec:doped}

\begin{figure*}[t!]
    \centering
    \includegraphics{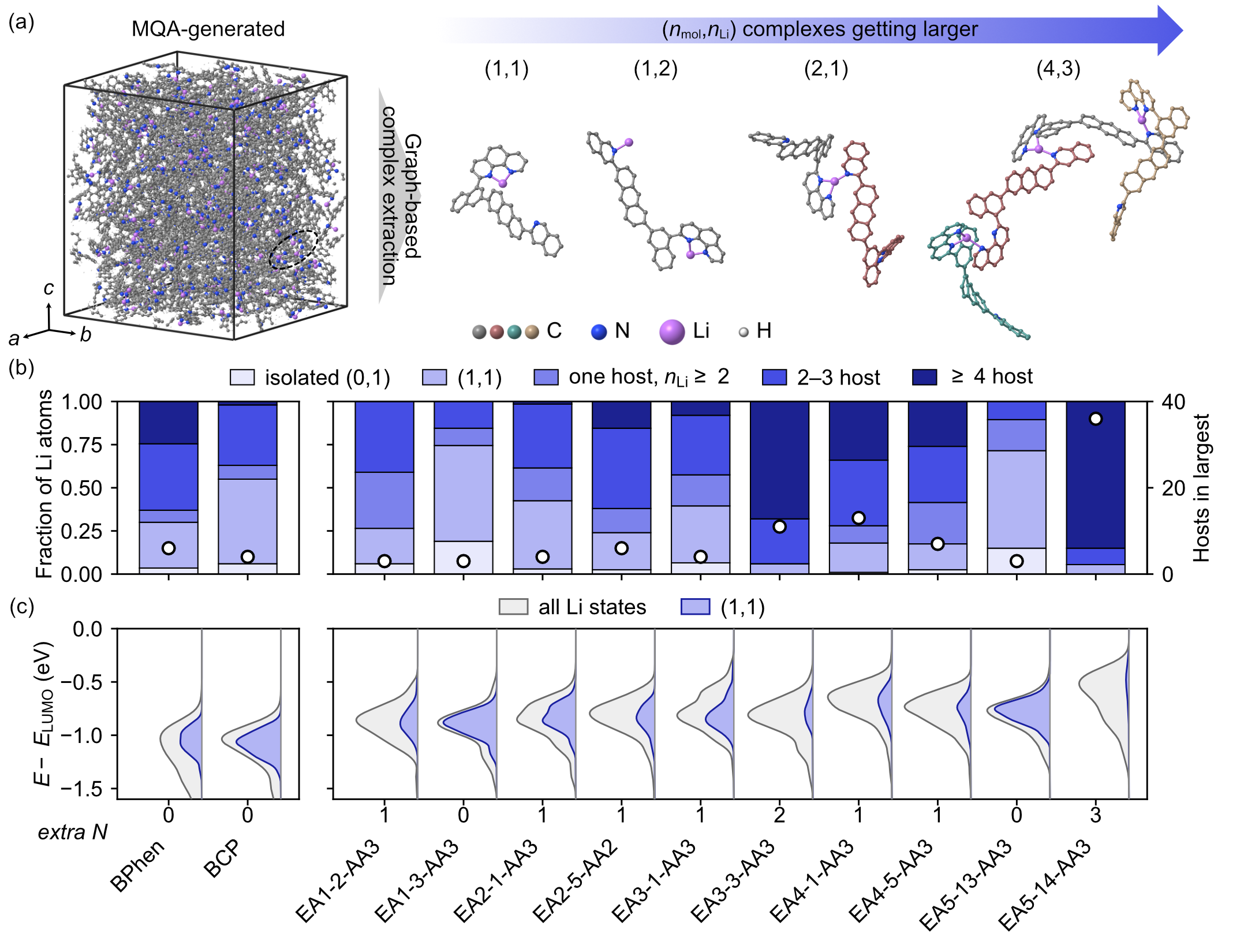}
    \caption{Host--Li coordination and Li-induced states in Li-doped films of the ten final candidates and the reference hosts BPhen and BCP. (a) MQA-generated cell and graph-based complex extraction. Hosts and Li atoms are nodes and Li--N bonds are edges, so each connected component is a complex labeled $(n_{\mathrm{mol}},n_{\mathrm{Li}})$. Examples of $(1,1)$, $(1,2)$, $(2,1)$, and $(4,3)$ complexes extracted from the cells are shown, with carbon atoms colored by host molecule. (b) Fraction of Li atoms by the type of complex, grouped by the numbers of host molecules and Li atoms as in the legend. White circles give the number of hosts in the largest complex of each cell (right axis). (c) Li-induced occupied orbital energies of all complexes (gray) and of $(1,1)$ complexes alone (blue) relative to the $E_\mathrm{LUMO}$ of the isolated host. Extra N above the host labels is the number of ring nitrogen atoms not in the phenanthroline pocket.}
    \label{fig:li-doped}
\end{figure*}

\begin{figure*}[t!]
    \centering
    \includegraphics[width=\textwidth]{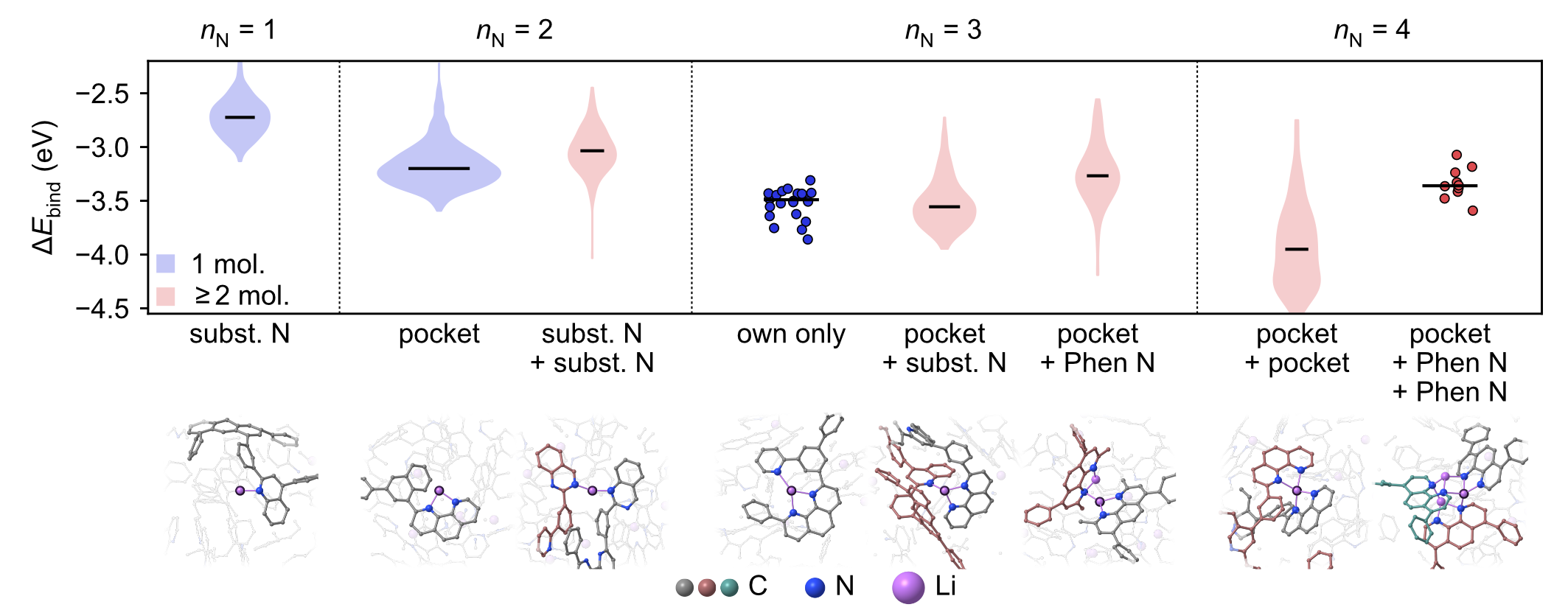}
    \caption{Li binding energy by coordination environment in the Li-doped films. $\Delta E_{\mathrm{bind}}$ (eqn~\eqref{eq:site_binding}) of every Li in the ten candidate cells and two reference cells, grouped by the number of coordinating N atoms $n_{\mathrm{N}}$ and, within each $n_{\mathrm{N}}$, by the source of those N atoms. ``Pocket'' denotes the N,N pocket of one phenanthroline unit, ``subst.\ N'' a ring nitrogen outside the pocket, and ``Phen N'' a single N of a phenanthroline N,N pocket whose other N is taken by another Li. Blue marks sites where Li is coordinated by one host molecule and red marks sites where two or more host molecules coordinate Li. Black lines mark the median for each group. The structures below each class are examples taken from the cells, with the molecule that supplies the pocket in gray, neighboring molecules in red and teal, N in blue, and Li in purple.}
    \label{fig:li-binding}
\end{figure*}

Since the fixed charges and predefined bonds in OPLS-AA limit its ability to describe how Li binds to different hosts, we model the doped films with SevenNet-Nano, a uMLIP that allows analysis of the atomistic behavior of Li during the simulation. For the ten candidates selected by pristine-film mobility, we generate Li-doped cells by MQA to examine which host--Li complexes form and how they contribute to the broad gap-state features observed experimentally. As shown in Fig.~\ref{fig:li-doped}a, host--Li complexes are extracted from the doped cells as connected components of the Li--N bonding graph and labeled by their numbers of host molecules and Li atoms $(n_{\mathrm{mol}},n_{\mathrm{Li}})$. The $(1,1)$ complexes have the stoichiometry of the complex used to compute the molecular descriptor $\Delta_{\mathrm{Li}}$, which is one of them, whereas $(1,2)$ and $(2,1)$ have one excess Li and one excess host, respectively. We then calculate the Li-induced states of the extracted complexes by DFT and the Li binding energies in the annealed cells with SevenNet-Nano.

To compare Li coordination across hosts at the same host-to-Li ratio, we model each doped film with 200 host molecules and 200 Li atoms (1:1). Because co-deposited films require longer annealing for Li to coordinate with the hosts (Fig.~S10), we use MQA to make the comparison across hosts computationally practical with SevenNet-Nano. We insert Li atoms at random positions in each host cell and allow them to find coordination sites during MQA. SevenNet-Nano reproduces DFT forces on $(1,1)$ complexes of the candidates with a force MAE below 0.11~eV~\AA$^{-1}$ (Fig.~S11).

We anneal Li-doped cells with SevenNet-Nano for ten candidates and two reference hosts, BPhen and BCP. The resulting 12 Li-doped cells contain complexes with a range of stoichiometries beyond $(1,1)$, as shown in Figs.~S12 and S13. Figure~\ref{fig:li-doped}b shows the fraction of Li atoms in complexes grouped by the number of host molecules involved, and the distribution differs from host to host. Previous studies, including those on BPhen, used the $(1,1)$ complex to model the electronic states.\cite{kim2025deterioration,muruganantham2026} Our results show, however, that $(1,1)$ alone does not describe the Li-doped film and that a solid-state model is needed to capture the actual coordination environments.

To see how the different host--Li complexes contribute to the gap-state distribution, we calculate the electronic states of each extracted complex by DFT and combine the resulting Kohn--Sham orbital energies into a single distribution. In Fig.~\ref{fig:li-doped}c, the distribution for all host--Li complexes (gray) extends deeper than the distribution for $(1,1)$ complexes alone (blue). The calculated distributions are consistent with the gap-state features observed by photoemission in Li-doped BPhen\cite{kim2017} and BCP,\cite{parthasarathy2001} which the $(1,1)$ complex alone cannot explain. In particular, the deepest calculated states extend to about 2~eV below the lowest unoccupied molecular orbital (LUMO) and may contribute to the deeper of the two peaks reported for Li-doped BCP.\cite{parthasarathy2001,kim2017} Multiple host--Li stoichiometries occur in the simulated cells (Fig.~\ref{fig:li-doped}b), and their inclusion extends the calculated distribution to deeper energies (Fig.~\ref{fig:li-doped}c). For the ten candidates as well, the $(1,1)$ states lie near the main peak, while the other complexes broaden the distribution and form a tail whose extent varies among hosts.

How strongly the host binds Li is also critical to n-CGL stability. Li migration has been linked to n-CGL degradation,\cite{kim2025deterioration,oh2026jiec} motivating efforts to limit metal migration through host design.\cite{muruganantham2026,li2025} To identify the coordination environments that bind Li most strongly in the doped films, we calculate the binding energy of each Li atom in each candidate cell as
\begin{equation}
\Delta E_{\mathrm{bind}}=E_{\mathrm{cell}}-E_{\mathrm{cell}-\mathrm{Li}}-E_{\mathrm{Li}},
\label{eq:site_binding}
\end{equation}
where $E_{\mathrm{cell}}$ is the energy of the annealed cell, $E_{\mathrm{cell}-\mathrm{Li}}$ is the energy of the same cell with that one Li atom removed and no further relaxation, and $E_{\mathrm{Li}}$ is the energy of an isolated Li atom, all evaluated with SevenNet-Nano. A more negative $\Delta E_{\mathrm{bind}}$ means a more strongly bound Li. Figure~\ref{fig:li-binding} shows that Li tends to bind more strongly as the Li--N coordination number $n_{\mathrm{N}}$ increases. Compared with Li held only by the N,N pocket of one phenanthroline ($n_{\mathrm{N}}=2$, blue violin), Li is bound more tightly at sites that coordinate it with more N atoms. For $n_{\mathrm{N}}\geq 2$, two or three molecules can participate in Li coordination, so even sites with the same coordination number can differ in which molecules supply the N atoms. Among sites coordinated only by phenanthroline N atoms, Li binds most strongly, as judged by the median binding energy, when it is chelated by two pockets ($n_{\mathrm{N}}=4$, pocket + pocket). When a neighboring Li competes for the same pocket so that each pocket supplies only one of its N atoms (denoted + phen N or + 2 phen N), the binding is weaker than at other sites with the same $n_{\mathrm{N}}$.

Li binds more strongly to a pocket plus a ring N from a neighboring host ($n_{\mathrm{N}}=3$, pocket + subst.\ N) than to the pocket alone. Figure~\ref{fig:li-doped}b shows that EA3-3-AA3 and EA5-14-AA3, each with at least two additional ring N atoms, form large complexes and leave almost no isolated Li. By contrast, EA1-3-AA3 and EA5-13-AA3 have no additional ring N atoms and leave the most isolated Li among the candidates. Even without a neighboring host, the pocket and an additional ring N on the same molecule can bind Li more strongly than the pocket alone ($n_{\mathrm{N}}=3$, own only). The stronger binding at sites with an additional ring N suggests a way to design hosts that may limit Li migration.

\section{Discussion}
In this study, we developed a molecule-to-film framework that extends molecular screening of n-CGL hosts to account for electron transport and Li coordination in amorphous films. This framework allowed us to identify design principles for phenanthroline-based n-CGL hosts by comparing their molecular and film properties. At the molecular level, we found that replacing an aromatic C--H with N raised EA in 96\% of the 825 matched pairs, whereas adding a phenyl group at fixed nitrogen count generally lowered the single-complex $\Delta_{\mathrm{Li}}$ in the screened pairs (Fig.~S14). For 34 of the 37 parents that allowed both modifications, N substitution gave a larger median change in EA than phenyl addition (Fig.~S14e--g), suggesting that N substitution can raise EA toward the target window for parents below it. When the aim is to lower the reorganization energy $\lambda$, the attachment position offers another route. Although N substitution did not consistently lower $\lambda$, moving the same substituent from the 4/7 to the 5/6 position on the phenanthroline core lowered $\lambda$ in 71 of 75 pairs (Fig.~S15).

In the solid state, our calculations showed that a low molecular $\lambda$ alone did not predict high out-of-plane mobility in the pristine films. We observed larger average intermolecular coupling in films with stronger in-plane alignment (Fig.~S8), but films with similar average coupling still differed substantially in mobility (Fig.~S9). When we accounted for the connectivity of the hopping sites through the critical conductance, we found a close relationship with out-of-plane mobility across the 40 candidates (Fig.~\ref{fig:pristine}b). For hosts with similar molecular properties, the comparison therefore favors films in which fast hops form a continuous path along the film normal.

In the Li-doped films, we found that Li could bind to more than one host, forming complexes beyond the isolated $(1,1)$ structure used in molecular screening. When we included the complexes extracted from the films, the calculated gap-state distribution extended to deeper energies, helping to explain the broad features observed by photoemission in Li-doped BPhen and BCP.\cite{parthasarathy2001,kim2017} The neighboring host also contributed to Li binding. In each of the eight hosts with additional ring N atoms, Li bound more strongly on average to a phenanthroline pocket with a ring N from a neighboring host than to the pocket alone (Fig.~S16). The additional contact changes the coordination number and geometry around Li, suggesting that one way to strengthen binding is to place a ring N where it can reach Li in a neighboring pocket.

In conclusion, our active exploration strategy expanded the pool of phenanthroline derivatives from 1.2 to 1.7 million molecules, from which we selected 40 candidates across five EA windows. Across the pristine films, out-of-plane mobility tracked the connectivity of hopping paths. In the ten hosts selected for Li doping, the local coordination environment influenced both the energies of Li-induced states and the strength of Li binding. By extending molecular screening to the amorphous film environment of tandem OLEDs, we provide a more realistic basis for n-CGL host discovery and identify design principles for tuning molecular energy levels, electron transport, and Li binding.

\section{Methods}
\subsection{Chemical-space construction}
\label{sec:chemical_space_construction}
The initial chemical space is generated from phenanthroline by the six transformation rules of Fig.~\ref{fig:initial}a, encoded as seven reaction templates (Table~S1). We represent molecules using the simplified molecular input line entry system (SMILES) and define the templates using the SMILES arbitrary target specification (SMARTS) language. Every template is applied at every matching site of each parent, and products are deduplicated by canonical SMILES against all earlier generations. Products are kept only if they retain a phenanthroline unit with unsubstituted 3 and 8 positions. Generations 1 to 5 are propagated exhaustively. For generations 6 to 10, only representative parents are propagated. The Morgan fingerprints (radius 2, 2,048 bits) of the previous generation are projected onto 1,800 principal components and clustered by $k$-means with $k=5{,}217$, and the molecule nearest each centroid is taken as a parent, so each generation has 5,217 parents. The number of principal components and $k$ are selected with Optuna\cite{optuna} by Bayesian optimization of a Tanimoto margin score under a target pool size of $10^{6}$ to $1.5\times10^{6}$ molecules (Supplementary Note~1). The completed pool contains 1,215,159 molecules, and the same clustering with $k=5{,}000$ selects the initial DFT dataset.

\subsection{Molecular DFT calculations}
\label{sec:methods_property_cal}
Molecular properties are computed with ORCA 6.1\cite{orca} using the Becke three-parameter Lee--Yang--Parr (B3LYP) functional\cite{becke1993,lee1988,stephens1994} and the 6-31G* basis set.\cite{hariharan1973} To account for the solid environment, screening by the surrounding molecules is approximated with the conductor-like polarizable continuum model (CPCM)\cite{barone1998} using a molecule-specific permittivity from the Clausius--Mossotti relation,
\begin{equation}
\varepsilon=\frac{1+2x}{1-x},\qquad x=\frac{4\pi\alpha}{3V},
\label{eq:cm}
\end{equation}
where $\alpha$ is the isotropic polarizability and $V$ is the CPCM cavity volume of the neutral molecule. Neutral, cationic, and anionic states are optimized independently in the molecule-specific CPCM medium. The adiabatic IE and EA are total-energy differences between the relaxed charged and neutral states, and the electron reorganization energy follows the four-point expression\cite{nelsen1987}
\begin{equation}
\lambda=\left[E^{-}(Q_{0})-E^{-}(Q_{-})\right]+\left[E^{0}(Q_{-})-E^{0}(Q_{0})\right],
\label{eq:electron_reorganization}
\end{equation}
where $E^{q}(Q_{q'})$ is the energy of charge state $q$ at the geometry optimized for $q'$. The Li-induced descriptor is
\begin{equation}
\Delta_{\mathrm{Li}}=\mathrm{IE}_{\mathrm{host:Li}}-\mathrm{EA}_{\mathrm{host}},
\label{eq:deltali}
\end{equation}
where $\mathrm{IE}_{\mathrm{host:Li}}$ is the adiabatic IE of a one-host--one-Li complex optimized from a Li atom placed at a phenanthroline N,N pocket, in the same medium as the host. For hosts with several inequivalent pockets, the largest $\Delta_{\mathrm{Li}}$ is used.

\subsection{RGCN model and uncertainty estimation}
A multi-task RGCN predicts IE, EA, $\lambda$, and $\Delta_{\mathrm{Li}}$ from the molecular graph. Nodes carry 14 atomic features, and bonds fall into seven relation types by element pair and bond order. The network has a 512-dimensional encoder, relation-specific message-passing layers with gated skip connections and parametric rectified linear unit (PReLU) activations, and a prediction head, with dropout of 0.10 after each convolutional block and between head layers (Table~S2). The DFT-labeled molecules are split 8:1:1 into training, validation, and test sets; the first two query sets are added to training, and from the third query onward the whole labeled set is split again at 8:1:1. Targets are min--max scaled on the training set, and the model is trained from scratch in every cycle for 80 epochs with the rectified Adam (RAdam) optimizer\cite{radam2020} (learning rate $5\times10^{-4}$, batch size 32), selecting the checkpoint with the highest mean validation $R^2$. Predictive uncertainty is obtained by Monte Carlo dropout with 10 forward passes for the pool and 30 for the DFT-labeled sets, and $\sigma$ is the standard deviation of the score $\mathcal{S}$ across forward passes.

\subsection{AL and AA algorithm}
\label{sec:methods_al_aa}
Active exploration proceeds in cycles. In each cycle $t$ the current RGCN evaluates the pool, which comprises the initial chemical space and all molecules generated in earlier AA rounds, excluding those already labeled; in AL2, only the AA1 products grown from
EA5 parents had been added. $\mathcal{S}_t(x)$ and $\sigma_t(x)$ denote the score of eqn~\eqref{eq:score} and its uncertainty predicted by the model of cycle $t$. Molecules must satisfy $\mathrm{IE}-\mathrm{EA}>3.2$~eV and are assigned to the five EA windows. AL selects 400 molecules per cycle, 50 from each of EA1 to EA4 and 200 from EA5, by the upper-confidence-bound acquisition\cite{srinivas2010}
\begin{equation}
a_t(x)=\mathcal{S}_t(x)+\alpha_t\sigma_t(x).
\end{equation}
Within each window the top 10\% of molecules by predicted score form the high-score region. $\alpha_t$ is scanned from 5 to 30 in steps of 0.5, and the smallest value for which at least one third of the selected molecules fall outside the high-score region is adopted. Four cycles raise the labeled set from 5,000 to 6,600 molecules.

AA selects 10,000 parents per round from the high-score regions with the same window allocation. Within each quota, 50\% of the parents are the highest-scoring molecules, 20\% are chosen for structural diversity, 10\% at random, and 20\% are reserved for molecules bearing an additional azine ring ortho to a phenanthroline nitrogen, which forms a second N,N pocket. The diversity quota is drawn from the high-score region after the top-scoring quota has been removed, taking the molecules with the lowest
\begin{equation}
\bar{T}(x)=\frac{1}{|R(x)|}\sum_{x'\in R(x)}T(x,x'),
\label{eq:tbar}
\end{equation}
where $T$ is the Tanimoto similarity between Morgan fingerprints (radius 2, 2,048 bits) and $R(x)$ is the set of all other remaining molecules of the region in that window. $\bar{T}(x)$ therefore measures how much a molecule resembles the already preferred part of the region, not the similarity among the selected molecules themselves. This rule is used for all windows in AA2 and AA3 and for EA5 in AA1. For EA1 to EA4 in AA1, the diversity quota is instead ranked by $\mathcal{S}_t(x)-w\,\bar{T}(x)$, with $\bar{T}$ computed from RDKit (version 2026.03.2)~\cite{rdkit} topological fingerprints against the higher-ranked molecules only and $w$ chosen as the smallest value for which the quota reaches one validation MAE below the lowest score of the top-scoring quota. Once the parents have been selected, the seven forward templates and their reverse reactions are applied at every matching site of each parent, and products are kept if they are new and pass structural filters on ring fusion, ring count, N--N bonds, and steric crowding. Three rounds add 80,492, 178,435, and 259,882 molecules, for a pool of 1,733,968. A fourth round is generated only to test saturation.

\subsection{Pristine-film generation and charge-transport calculations}
\label{sec:methods_pristine}
OPLS-AA parameters for the reference hosts and the 40 candidates are generated with LigParGen.\cite{ligpargen2017} Partial charges are replaced by charges from electrostatic potentials using a grid-based method (CHELPG),\cite{breneman1990} computed at the B3LYP/6-31G* level on B3LYP-D3/6-31G* geometries\cite{grimmed3,grimme2011} and averaged over equivalent atoms. Torsions of the 192 rotatable bonds between conjugated units in the 40 candidates are also refitted; the reference hosts keep the LigParGen torsions. The rotors are grouped into 17 classes by the OPLS-AA atom types of the central dihedral and the presence of an aromatic nitrogen within three bonds. Across the 17 classes, 39 representative rotors are scanned at the B3LYP-D3/6-31G* level on a $15^{\circ}$ grid with multi-start constrained optimization,\cite{qiu2020} and Fourier coefficients are fitted to the difference between the DFT profile and the molecular mechanics (MM) energy without the target torsion. Fitted parameters are transferred to the remaining rotors of the same class. After refitting, the median error of the torsional barriers of the scanned rotors drops from 3.06 to 0.67~kcal~mol$^{-1}$, and leaving one scanned rotor out and predicting it from the rest of its class changes its barrier by only 0.04 to 0.12~kcal~mol$^{-1}$ (Supplementary Note~2).

Classical molecular dynamics (MD) simulations use the Large-scale Atomic/Molecular Massively Parallel Simulator (LAMMPS)\cite{lammps} with a 13~\AA{} cutoff for nonbonded interactions, the particle--particle particle--mesh (PPPM) method\cite{pppm1998} for long-range electrostatics, a velocity-rescaling thermostat,\cite{csvr} a Berendsen barostat\cite{berendsen} for isothermal--isobaric (NPT) runs, and a 1~fs time step. MQA of the reference hosts follows the protocol of Mondal et al.\cite{mondal2021} on 200-molecule cells. Simulated deposition follows refs.~\citenum{youn2018,yoo2019,degitz2022} on a fixed two-layer face-centered cubic C$_{60}$(111) substrate in a cell periodic in the film plane, at least $3L$ wide with $L$ the molecular length. Molecules are injected in pairs about 15~\AA{} above the surface at 2~\AA~ps$^{-1}$ every 100~ps for the candidates (for the reference hosts, 1~\AA~ps$^{-1}$ every 250~ps with a 10~\AA{} cutoff, settings that give comparably relaxed films; their films are grown in two stages, the second on a substrate of frozen molecules from the first). The film equilibrates at 400~K between injections, and deposition continues until the film exceeds 40~\AA{} in thickness to ensure a sufficiently thick bulk region for subsequent analysis. We sample the bulk region with a window of about 20~\AA{} selected from the density and orientation profiles, replicate it four times along the normal, relax the stack to remove the artificial interfaces, and equilibrate it at 300~K and 1~atm with a Nos{\'e}--Hoover thermostat and barostat\cite{nose1984,hoover1985} (Supplementary Note~3). Orientation is quantified by $S=(3\langle\cos^{2}\theta\rangle-1)/2$ with $\theta$ the angle between a molecular axis and the film normal, so that $S=-0.5$, $0$, and $1$ denote in-plane, isotropic, and normal alignment of that axis. The long and short axes are the principal axes of smallest and largest moment of inertia, and the aspect ratio $L/T$ is the ratio of the molecular lengths along them in the isolated molecule.

We use VOTCA\cite{votca} to calculate the mobility of the deposited films. Site energies are obtained by polarizable embedding with atomic multipoles from Gaussian distributed multipole analysis (GDMA)\cite{stone2005} of B3LYP/6-31G* densities and Thole-model polarizabilities,\cite{thole1981,vanduijnen1998} with a 3~nm polarizable and 5~nm static region, as $E_i=E_i^{(-)}-E_i^{(0)}$, and $\sigma_e$ is their standard deviation. Electronic couplings $J_{ij}$ are computed with Zerner's intermediate neglect of differential overlap (ZINDO) method\cite{ridley1973,kirkpatrick2008} with a three-orbital LUMO block for pairs within 1~nm, and $\langle J^{2}r^{2}\rangle$ averages $J_{ij}^{2}r_{ij}^{2}$ over pairs in contact, defined as pairs whose minimum interatomic distance is below 3.5~\AA{}. Hopping rates follow eqn~\eqref{eq:marcus} at 300~K with the intramolecular $\lambda$ of the isolated molecule computed in vacuum at the B3LYP-D3/6-31G* level, as in the standard VOTCA workflow. The mobility $\mu_{zz}$ is obtained from single-carrier kinetic Monte Carlo on the hopping network at 300~K under a field of $9\times10^{6}$~V~m$^{-1}$ along the film normal, and the full conductance in eqn~\eqref{eq:conductance} is $G_{ij}=(e^{2}/k_{\mathrm{B}}T)\,k_{ij}p_i^{0}$; $G_c$ is reported without the constant prefactor, in s$^{-1}$. For $G_c$, edges are added in descending order of $G_{ij}$, and the network is taken to percolate when the connected cluster first links a molecule to its own periodic image across the cell along $z$, which is the condition for a carrier to cross the film (Supplementary Note~4).

\subsection{Li-doped film generation and host--Li complex analysis}
\label{sec:methods_doped}
Host cells of 200 molecules are prepared with Packmol\cite{packmol} and OPLS-AA, and 200 Li atoms are inserted into the free volume at random positions at least 1.9~\AA{} away from any other atom. MQA uses SevenNet-Nano\cite{sevennetnano2026} with Grimme's D3 dispersion correction and a 1~fs step, melting at 600~K for 100~ps, quenching to 300~K over 100~ps, and annealing at 300~K for 100~ps, all under anisotropic NPT at 1~atm, with one cell per host. For comparison, Li-doped BPhen and BCP are co-deposited with SevenNet-Nano by alternating host and Li insertion at 300~K (Supplementary Note~5).

We then extract complexes from the generated cells by graph analysis. Hosts and Li atoms are nodes of a bipartite graph whose edges are Li--N bonds, and each connected component is a complex $(n_{\mathrm{mol}},n_{\mathrm{Li}})$. A Li--N bond is assigned below 2.6~\AA{}, the first minimum of the Li--N radial distribution function. For the coordination analysis of Fig.~\ref{fig:li-binding}, $n_{\mathrm{N}}$ of a Li atom is the number of N atoms bonded to it. Each N is classified by ring topology as phenanthroline (one of the two N atoms of a pocket) or substituted N.

To obtain the merged gap states of a Li-doped cell, every complex containing both hosts and Li is computed as a single point in ORCA at the B3LYP/6-31G* level. The geometry is taken from the cell without relaxation, the CPCM permittivity is the host-specific value obtained at the molecular screening stage, and the spin multiplicity is the lowest-energy one among the computed spin states. Li-induced states are those of the $n_{\mathrm{Li}}$ highest-lying electrons of each complex, counted with their occupancy. Energies are referenced to the LUMO of the relaxed isolated host, and distributions are Gaussian kernel density estimates with Scott's bandwidth. Complexes larger than 700 atoms are partitioned by clustering Li atoms within 5.5~\AA{} and pooling the fragments, which changes the levels by 63~meV on average in a test on smaller complexes (Supplementary Note~6). Separately, the site binding energy of each Li, eqn~\eqref{eq:site_binding}, is evaluated with SevenNet-Nano on the annealed cell without relaxation after the Li is removed, with $E_{\mathrm{Li}}$ the energy of an isolated Li atom at the same level.

\section*{Author contributions}
Jaehoon Kim, Jaesun Kim, Jisu Kim, and Seungwu Han conceived the study.
Jaehoon Kim, Jaesun Kim, and Jisu Kim developed the codebase for the molecule-to-film discovery framework.
Jaehoon Kim and Jisu Kim performed the DFT calculations and atomistic film simulations.
Jaehoon Kim, Jaesun Kim, and Jisu Kim analyzed and interpreted the results.
Jinmu You contributed to discussions that shaped the direction of the study.
Jaehoon Kim, Jaesun Kim, Jisu Kim, and Seungwu Han prepared the manuscript.
All authors contributed to discussions and approved the final manuscript.

\section*{Conflicts of interest}
There are no conflicts to declare.

\section*{Data availability}
The data supporting this article have been included as part of the Supplementary Information\dag{} of this article. Data for this paper, including the DFT dataset, the RGCN models, the deposited and stacked film structures, and the transport and Li-doping results, are available at Zenodo at \url{https://doi.org/10.5281/zenodo.25243134}. The code for molecular generation, active learning, screening, film deposition, charge transport and Li doping is available in the project GitHub repository (\url{https://github.com/MatJHoon/ncgl-code}) and archived at Zenodo at \url{https://doi.org/10.5281/zenodo.25240033}. The SevenNet code utilized in this study is available in the project GitHub repository (\url{https://www.github.com/MDIL-SNU/SevenNet}).

\section*{Acknowledgements}
This research was supported by the Nano \& Material Technology Development Program through the National Research Foundation of Korea (NRF) funded by Ministry of Science and ICT (RS-2026-25542918). The computations were carried out at Korea Institute of Science and Technology Information (KISTI) National Supercomputing Center (KSC-2025-CRE-0284).



\balance


\bibliography{references} 
\bibliographystyle{rsc} 
\end{document}